\documentclass[pdflatex,sn-mathphys-num]{sn-jnl}

\usepackage{graphicx}
\usepackage{amsmath,amssymb,amsfonts}
\usepackage{amsthm}
\usepackage{booktabs}
\usepackage{xcolor}
\usepackage{url}

\theoremstyle{plain}
\newtheorem{theorem}{Theorem}[section]
\newtheorem{proposition}[theorem]{Proposition}
\newtheorem{lemma}[theorem]{Lemma}
\newtheorem{corollary}[theorem]{Corollary}
\theoremstyle{remark}
\newtheorem{example}[theorem]{Example}
\newtheorem{remark}[theorem]{Remark}
\theoremstyle{definition}

\newcommand{\Sp}{\mathrm{Sp}}
\newcommand{\sgn}{\operatorname{sgn}}
\newcommand{\sign}{\operatorname{sign}}
\newcommand{\tr}{\operatorname{tr}}
\newcommand{\muCZ}{\mu_{\mathrm{CZ}}}
\newcommand{\muRS}{\mu_{\mathrm{RS}}}
\newcounter{tabrem}

\begin{document}

\title[Frame dependence of transient eigenvalue excursions]{Frame dependence of transient eigenvalue
excursions of periodic orbits and the Conley--Zehnder index}

\author*{\fnm{Fu-Yuen} \sur{Hsiao}}\email{fyhsiao@mail.tku.edu.tw}

\affil*{\orgdiv{Department of Aerospace Engineering}, \orgname{Tamkang University},
\orgaddress{\city{New Taipei City}, \country{Taiwan}}}

\abstract{The eigenvalues of the state transition matrix (STM) of a periodic orbit are often monitored
within a period; their excursions off the unit circle have been interpreted as transient instability.
We show that these eigenvalues depend on the frame in which the errors are expressed, even among physically realizable periodic orthogonal frames; singular values, by contrast, are
unchanged under orthogonal frame changes. For a stable Earth--Moon distant retrograde orbit, the largest
intra-period eigenvalue modulus is 19.6 in synodic axes and 9.4 in radial/in-track/cross-track axes, while
the STM norm is identical. In orthogonal or symplectic frames, excursions are sufficient but
not necessary indicators of error amplification, and when the transverse monodromy is semisimple and elliptic they can
be removed by a contractible periodic symplectic change of frame. Their content invariant under contractible symplectic changes of frame is the
Conley--Zehnder index, the signed count of eigenvalue passages through $1$. We give an interval
formula for this count that needs no crossing locations, an adjugate-based diagnostic for
missed equal-sign crossing pairs, and a rule that transfers the index along a family to orbits
arbitrarily close to a degenerate one. The method is validated on 175 published
benchmark orbits of the circular restricted three-body problem: it reproduces 180 of the 184 published
indices of identified orbits, and the few remaining differences are accounted for.
The results apply to navigation and station keeping on periodic orbits, to catalogues of orbit
families for cislunar mission design, and potentially to rendezvous near periodic orbits.}


\maketitle

\section{Introduction}\label{sec:intro}

Linear stability of a periodic orbit is decided by its monodromy matrix, the state transition matrix
(STM) evaluated after one period. Within a period the STM carries more information, and it is natural to
ask what that information means. For Hamiltonian systems the STM $\Phi(t)$ is symplectic at every
instant, its eigenvalues come in reciprocal pairs, and one can follow them as $t$ runs from $0$ to $T$.
Two earlier studies by the author and Scheeres took this view. The first considered formation flight
about a halo orbit of the Hill problem that had been stabilized by feedback
\citep{HsiaoScheeres2002}: all monodromy eigenvalues lie on the unit circle, the winding numbers of the
relative motion are set by the control gain, and the total winding angle of each mode is known only
modulo $2\pi$. The second followed the eigenvalues of $\Phi(t)$ within one period
\citep{HsiaoScheeres2006}. It derived differential equations for their motion, necessary and sufficient
conditions for them to leave the unit circle (a Krein-type collision in the time parameter), and
conditions for them to return. It called the phenomenon \emph{transient instability} and related it to
the growth of the scaled norm of the STM and to the amplification of navigation errors.

This paper asks which part of that intra-period eigenvalue motion is physical. The question has close
relatives in other fields. Floquet's theorem \citep{Floquet1883} reduces a periodic linear system to a
constant one by a periodic change of variables, so quantities computed inside a period depend on the
variables used; the monodromy is preserved up to conjugacy, and hence its Floquet multipliers are
unchanged. In control theory it is well known that the
instantaneous (frozen-time) eigenvalues of $A(t)$ do not decide the stability of $\dot x=A(t)x$
\citep{JosicRosenbaum2008}. In fluid mechanics, eigenvalue-based vortex criteria were found to depend on
the rotation of the observer, which led to frame-indifferent definitions \citep{Haller2005}. In
mathematics, the eigenvalues of a symplectic path $\Psi(t)$ and their bifurcations as $t$ varies have
been studied in their own right \citep{Ekeland1990,ChangLongWang2019}, and the topology of such paths is
captured by the Conley--Zehnder (CZ) index \citep{ConleyZehnder1984,RobbinSalamon1993,SalamonZehnder1992,Long2002}.
In astrodynamics the CZ index has recently become a practical tool for organizing families of periodic
orbits of the circular restricted three-body problem (CR3BP) into bifurcation graphs
\citep{Aydin2023arXiv,Moreno2024,AydinBatkhin2025,Aydin2025arXiv,Aydin2026arXiv,JoungVanKoert2025,JoungKohVanKoert2026}.

To our knowledge these strands have not been brought together for the intra-period eigenvalues of
Hamiltonian periodic orbits. In particular, it has not been stated explicitly in the astrodynamics
literature that the excursions studied in \citep{HsiaoScheeres2006} depend on the frame, nor which part of
them survives a change of frame. This paper answers both questions and turns the answer into a
computational method. The underlying mathematics is classical; the contributions lie in its formulation
for this problem and in the computations. In particular, the localization of the index at crossings and
its behaviour at degenerate end points are due to \citet{RobbinSalamon1993}; what
Sections~\ref{sec:compute} and~\ref{sec:family} add is a formulation based on the adjugate, which avoids
crossing eigenvectors and applies unchanged to the end-point path of a family. With this in mind, the
contributions of the paper are the following.
\begin{enumerate}
\item[(C1)] \emph{Frame dependence and error growth} (Section~\ref{sec:frame}). Intra-period eigenvalues
change under periodic changes of frame, including physically realizable orthogonal frames, while
singular values are unchanged by orthogonal frames. In orthogonal or symplectic frames an excursion off
the unit circle implies error amplification, but the converse is false, and if the transverse monodromy is semisimple and elliptic, every excursion
can be removed by a
contractible periodic frame. What cannot be removed is the signed count of passages through $1$, i.e.\
the CZ index.
\item[(C2)] \emph{A crossing-form computation of the index} (Section~\ref{sec:compute}) that does not
need to locate crossings, with an adjugate-based condition that rules out missed equal-sign crossing
pairs when it is verified throughout an interval.
\item[(C3)] \emph{Index transfer along families} (Section~\ref{sec:family}) for orbits arbitrarily close
to a bifurcation, using only the end-point monodromy.
\item[(C4)] \emph{Numerical evidence} (Section~\ref{sec:numerics}): an Earth--Moon distant retrograde
orbit; the 175 benchmark orbits of \citet{Moreno2024}; a comparison with the $\rho$-winding method of
\citep{Aydin2023arXiv,Moreno2024}; and an explanation of the four benchmark indices that are
not reproduced.
\end{enumerate}

The rest of the paper is organized as follows. Section~\ref{sec:background} collects the background on symplectic paths and the CZ index.
Section~\ref{sec:discussion} discusses implications and limitations, and Section~\ref{sec:conclusions}
concludes. Proofs not given in the text are in Appendix~\ref{app:proofs}, conventions in
Appendix~\ref{app:conv}.

\section{Background}\label{sec:background}

\subsection{STM, monodromy and the transverse path}
Let $z=(q,p)\in\mathbb R^{2N}$ and $\dot z=J\nabla H(z)$ with
$J=\begin{pmatrix}0&I\\-I&0\end{pmatrix}$. Linearizing about a solution gives
\begin{equation}\label{eq:stm}
\begin{gathered}\dot\Phi(t)=J\,S(t)\,\Phi(t),\qquad \Phi(0)=I,\\ S(t)=\nabla^2H(z(t))=S(t)^\top .\end{gathered}
\end{equation}
Because $S$ is symmetric, $\Phi(t)^\top J\Phi(t)=J$ for all $t$: $\Phi(t)$ lies in the symplectic group
$\Sp(2N)$. Its eigenvalues therefore occur in quadruples $\lambda,1/\lambda,\bar\lambda,1/\bar\lambda$,
and a Hamiltonian periodic orbit can at best be spectrally stable (all eigenvalues on the unit circle).

For a $T$-periodic orbit of an autonomous system, $M=\Phi(T)$ is the monodromy matrix. It always has
the eigenvalue $1$ with algebraic multiplicity at least two: the flow direction $X_H$ is an
eigenvector, and a direction transverse to the energy surface completes, in general, a Jordan block
(the energy--period shear). The linearized flow preserves $\ker dH$ along the orbit and maps $X_H$ to
$X_H$, so it induces a flow on the quotient $\ker dH/\mathrm{span}\{X_H\}$, which is symplectic of
dimension $2n$, $n=N-1$. Representing this induced flow in a periodic symplectic frame gives a path
$W:[0,T]\to\Sp(2n)$, the \emph{transverse} (reduced) STM; the chosen complement is only a way of
representing the quotient and is not itself preserved by the full linearized flow. We use the frame of \citet{Moreno2024}, which is built from $\nabla H$ and
is periodic with the orbit; then $W(0)=I$ and $W(T)$ is the transverse monodromy. For the spatial CR3BP
$N=3$ and $n=2$.

\subsection{Floquet decomposition}
Since $\Phi(t+T)=\Phi(t)M$, choosing a real matrix $B$ with $e^{BT}=M$ (for $M$ without negative real
eigenvalues; otherwise over $2T$) gives
\begin{equation}\label{eq:floquet}
\Phi(t)=P(t)\,e^{Bt},\quad P(t+T)=P(t),\quad P(0)=I .
\end{equation}
In the \emph{Floquet frame} $\zeta=P(t)^{-1}x$ the STM is $e^{Bt}$, whose eigenvalues $e^{\nu t}$ move
monotonically in modulus. The periodic factor $P(t)$ thus carries all intra-period behaviour that is not
already present in the monodromy.

\subsection{The Maslov cycle and the Conley--Zehnder index}
The \emph{Maslov cycle} is $\Sigma=\{W\in\Sp(2n):\det(W-I)=0\}$, the set of symplectic matrices with
eigenvalue $1$; its top stratum $\Sigma_1$ (one-dimensional kernel) is a smooth hypersurface. A path $W$
with $W(0)=I$ and $W(T)\notin\Sigma$ is called non-degenerate. Write $\dot W=JS_W W$ with $S_W$
symmetric. A time $t_k\in(0,T)$ with $W(t_k)\in\Sigma$ is a \emph{crossing}; its \emph{crossing form}
is the restriction of $S_W(t_k)$ to $\ker(W(t_k)-I)$. If all crossings are regular (non-degenerate
crossing forms), the CZ index, i.e.\ the Robbin--Salamon index of the graph of $W$ relative to the
diagonal, is \citep{RobbinSalamon1993}
\begin{equation}\label{eq:rs}
\muCZ(W)=\tfrac12\sign S_W(0)+\sum_{0<t_k<T}\sign\big(S_W(t_k)|_{\ker(W(t_k)-I)}\big),
\end{equation}
where $\sign$ is the signature. The index is thus a count of passages through the eigenvalue $1$
weighted by crossing-form signatures, with the prescribed half contribution of the start point;
degenerate end points are treated by the rules of \citet{RobbinSalamon1993}. Below we call it, for
short, the signed count of passages through $1$. The index is invariant under homotopies of $W$ that keep $W(0)=I$ and
keep $W(T)$ off $\Sigma$, and it satisfies the parity rule
$\sgn\det(I-W(T))=(-1)^{n-\muCZ(W)}$ \citep{SalamonZehnder1992,Long2002}. For orbit families it is
constant along a family and changes only when the end point $W(T)$ meets $\Sigma$, i.e.\ at
bifurcations through the eigenvalue $1$; this is the basis of the bifurcation graphs of
\citep{Aydin2023arXiv,Moreno2024}.

\begin{figure*}[t]
\centering
\includegraphics[width=\textwidth]{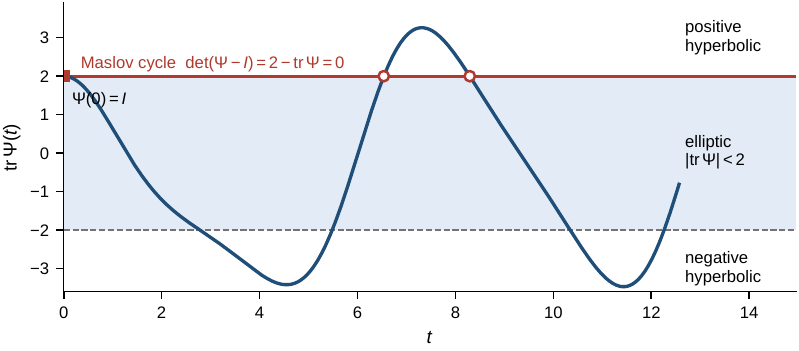}
\caption{Trace of a path in $\Sp(2)$ over two periods of $\ddot q+(0.8+0.9\cos t)q=0$. The path starts
at $\Psi(0)=I$ on the Maslov cycle $\tr\Psi=2$, makes a transient excursion into the negative
hyperbolic region (which does not meet $\Sigma$) and one into the positive hyperbolic region, which
crosses $\Sigma$ twice (open circles), and ends elliptic. Both crossings have positive crossing form, so
$\muCZ=\tfrac12\cdot2+1+1=3$, the index of an elliptic rotation by an angle in $(2\pi,4\pi)$. The
excursion through $+1$ is thus not a removable artefact: its signed count is the invariant}
\label{fig:sp2}
\end{figure*}

In $\Sp(2)$ the picture is elementary (Fig.~\ref{fig:sp2}). The eigenvalues satisfy
$\lambda+1/\lambda=\tr W$, so $|\tr W|<2$ is the elliptic band, $\tr W>2$ and $\tr W<-2$ are the
positive and negative hyperbolic regions, and $\Sigma=\{\tr W=2\}$ since $\det(W-I)=2-\tr W$. For a
rotation by total angle $\theta\notin2\pi\mathbb Z$ one has $\muCZ=2\lfloor\theta/2\pi\rfloor+1$: the
index counts complete turns that the monodromy alone, which knows $\theta$ only modulo $2\pi$, cannot
see. This is precisely the information on winding numbers that was missing in
\citep{HsiaoScheeres2002}.

\paragraph{Conventions.} Moreno et al.\ \citep{Moreno2024} use $\Omega=-J$. The index formulas, Lemma~\ref{lem:adj} and
Theorems~\ref{thm:interval}, \ref{thm:degen} and~\ref{thm:jump} hold verbatim with $\Omega$ in place of $J$,
provided $S$ is defined with the same matrix; the computations of Section~\ref{sec:numerics} use $\Omega$. Normal forms for symplectic
matrices follow \citet{Gutt2014NF}; the parabolic sign $s$ of the block
$\bigl(\begin{smallmatrix}1&s\\0&1\end{smallmatrix}\bigr)$ equals $-b$ in Long's notation $N_1(1,b)$ \citep{Long2002}, after
the change of convention described in Appendix~\ref{app:conv}. The sign $s$, the sign in
Eq.~\eqref{eq:csign} and Corollary~\ref{cor:bif}, and the map $\rho$ are stated for $J$; with $\Omega$ the
sign of $s$ is reversed (Appendix~\ref{app:conv}). Table~\ref{tab:conv} collects these conventions.

\begin{table*}[t]\centering\small
\caption{Sign conventions. Details in Appendix~\ref{app:conv}}\label{tab:conv}
\begin{tabular}{@{}lll@{}}
\toprule
 & $J$ (this paper) & $\Omega=-J$ \citep{Moreno2024}, Sect.~\ref{sec:numerics}\\
\midrule
Linearized flow & $\dot\Psi=JS\Psi$ & $\dot\Psi=\Omega S\Psi$\\
Eq.~\eqref{eq:rs}, Lemma~\ref{lem:adj}, Thms~\ref{thm:interval}, \ref{thm:degen}, \ref{thm:jump} & as stated & unchanged, $\Omega$ for $J$\\
Parabolic sign in Eq.~\eqref{eq:csign}, Cor.~\ref{cor:bif} & $s$ & $-s$\\
Polar map $\rho_{\rm pol}$ & $\det_{\mathbb C}(X+iY)$ & $\det_{\mathbb C}(X-iY)$\\
Positive index for positive definite quadratic $H$ & $\dot z=J\nabla H$ & $\dot z=\Omega\nabla H$\\
\bottomrule
\end{tabular}
\end{table*}

\section{Frame dependence of intra-period eigenvalues}\label{sec:frame}

A \emph{frame} is a continuous map $C:[0,T]\to GL(2N,\mathbb R)$ (or $GL(2n,\mathbb R)$ for transverse
paths); the error expressed in the frame is $\tilde x(t)=C(t)x(t)$. The frame is \emph{periodic} if
$C(T)=C(0)$, \emph{orthogonal} if each $C(t)$ is orthogonal with respect to the Euclidean metric of the
coordinates in which the errors are expressed, and \emph{symplectic} if each $C(t)$ lies in $\Sp(2N)$ in
canonical coordinates. Propositions~\ref{prop:frame} and~\ref{prop:growth}(i) hold for any frame,
Proposition~\ref{prop:growth}(iii) concerns orthogonal ones, and Theorems~\ref{thm:loop}
and~\ref{thm:remove} concern symplectic frames in canonical coordinates. The two notions are different. Expressing position and velocity errors in axes that
rotate with time, for example synodic axes or radial/in-track/cross-track (RIC) axes attached to the
spacecraft, is an orthogonal frame of the form $C(t)=Q(t)\oplus Q(t)$ with $Q(t)\in SO(3)$. Here the
error state is $(\delta r,\delta\dot r)$, position and velocity relative to the synodic frame, and
$Q(t)\oplus Q(t)$ resolves both vectors in the instantaneous axes; it is not the kinematic transformation
$\bigl(\begin{smallmatrix}Q&0\\\dot Q&Q\end{smallmatrix}\bigr)$ that results from differentiating a rotated position error,
which is not orthogonal. The coordinates $(r,\dot r)$ differ from the canonical $(q,p)$ by a constant
linear map that is not orthogonal, so eigenvalues agree in the two, but norms do not, and the STM
expressed in $(r,\dot r)$ preserves the symplectic form pulled back from $(q,p)$, not the standard $J$.
Expressed in canonical coordinates, $Q\oplus Q$ is symplectic when $Q(t)$ is a rotation about the axis
of the frame rotation (it then commutes with the cross-product matrix of that axis); this holds for the
synodic axes and for the RIC axes of a planar orbit, so in the example below both frames are orthogonal
and symplectic, whereas the RIC axes of a spatial orbit are orthogonal but in general not symplectic.

\begin{figure*}[t]
\centering
\includegraphics[width=\textwidth]{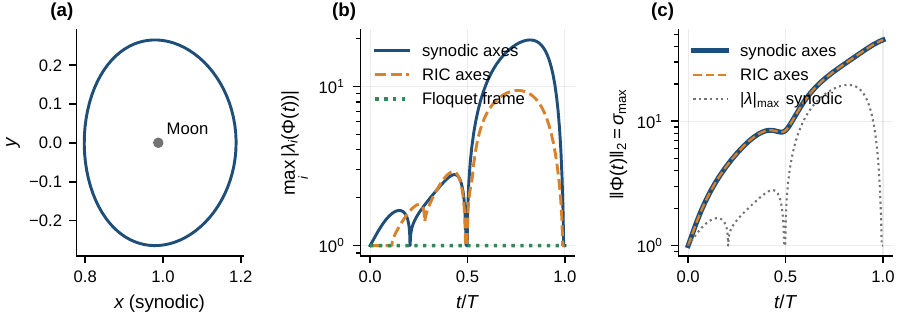}
\caption{Earth--Moon distant retrograde orbit ($\mu=0.012150586$, $x_0=1-\mu+0.2$, period $T=3.365$),
spectrally stable. (a) The orbit in the synodic frame. (b) Largest eigenvalue modulus of the STM during
one period, with errors expressed in synodic axes, in RIC axes (both orthogonal and periodic), and in
the Floquet frame. (c) The STM norm in synodic and RIC axes; the two curves coincide to $4\times10^{-14}$.
At $t=T$ all eigenvalues are on the unit circle, yet $\|M\|_2=45$. Errors are $(\delta r,\delta\dot r)$
in the respective axes; in canonical coordinates $(q,p)$ the eigenvalues are the same and
$\|M\|_2=27.6$}
\label{fig:dro}
\end{figure*}

\begin{proposition}[Change of frame]\label{prop:frame}
In the frame $C$ the STM is $\tilde\Phi(t)=C(t)\Phi(t)C(0)^{-1}$. If $C$ is constant, the eigenvalues of
$\tilde\Phi(t)$ and $\Phi(t)$ agree for all $t$. If $C$ is periodic, they agree at $t=T$, but in general
not for $0<t<T$.
\end{proposition}
\begin{proof}
$\tilde x(t)=C(t)\Phi(t)x(0)=C(t)\Phi(t)C(0)^{-1}\tilde x(0)$. A similarity requires the same matrix on
both sides, which holds for all $t$ when $C$ is constant and at $t=T$ when $C(T)=C(0)$. That the
intra-period eigenvalues differ in general is shown by the example at the end of this section
(Fig.~\ref{fig:dro}).
\end{proof}

\begin{proposition}[Eigenvalues versus error growth]\label{prop:growth}
Let $A$ be a real square matrix.
\begin{enumerate}
\item[(i)] $\max_i|\lambda_i(A)|\le\|A\|_2=\sigma_{\max}(A)$.
\item[(ii)] If $A\in\Sp(2N)$, then $\|A\|_2\ge1$, with equality if and only if $A$ is orthogonal. In particular, all eigenvalues
on the unit circle do not imply $\|A\|_2=1$.
\item[(iii)] If $C$ is an orthogonal frame, the singular values of $\tilde\Phi(t)$ and $\Phi(t)$ coincide
for every $t$.
\end{enumerate}
\end{proposition}
\begin{proof}
(i) The spectral radius is bounded by any induced norm. (ii) $A^\top A$ is symplectic and positive
definite, so its eigenvalues occur in pairs $\sigma^2,\sigma^{-2}$; hence $\sigma_{\max}\ge1$, with
equality iff $A^\top A=I$. The shear $\begin{pmatrix}1&c\\0&1\end{pmatrix}$, $c\neq0$, has both
eigenvalues equal to $1$ and norm $>1$. (iii) Multiplication by orthogonal matrices on either side
preserves singular values.
\end{proof}

Proposition~\ref{prop:growth}(i) shows that, in any frame, a spectral radius greater than one implies
amplification in the Euclidean norm of that frame. If $|\det\tilde\Phi(t)|=1$, which holds for the
Hamiltonian STM in orthogonal or symplectic frames, an eigenvalue off the unit circle forces one of
modulus greater than one, so the implication drawn in \citep{HsiaoScheeres2006} holds in such frames:
if an eigenvalue of $\tilde\Phi(t)$ leaves the unit circle, some initial error is amplified at time $t$.
For general invertible frames it fails; for instance $C(t)=e^{-\sin^2(\pi t/T)}I$ applied to
$\Phi\equiv I$ moves all eigenvalues inside the unit circle while contracting every error. Part (ii) shows that the converse fails: an error can be amplified while all eigenvalues stay
on the unit circle, the typical case being along-track drift, where a velocity error is converted into
a growing position error. Part (iii) shows that the amount of amplification is the same in all orthogonal
frames, for a fixed choice of error coordinates and Euclidean metric, whereas the eigenvalues are not
(Proposition~\ref{prop:frame}).

The next two results say how much freedom a frame has. Let $\mu(G)\in\mathbb Z$ denote the Maslov index
of a loop $G$ in $\Sp(2n)$, the generator of $\pi_1(\Sp(2n))\cong\mathbb Z$ being a full rotation in one
symplectic plane.

\begin{theorem}[Frame loops]\label{thm:loop}
Let $W$ be a non-degenerate transverse path and $C$ a periodic symplectic frame. Then
\[
\begin{gathered}\muCZ\big(C\,W\,C(0)^{-1}\big)=\muCZ(W)+2\mu(G),\\ G(t)=C(t)C(0)^{-1}.\end{gathered}
\]
In particular, a contractible periodic symplectic frame does not change the index.
\end{theorem}
\begin{proof}
$CWC(0)^{-1}=G\cdot\big(C(0)WC(0)^{-1}\big)$. Conjugation by a constant symplectic matrix does not change
the index, and multiplying a path by a loop $G$ adds $2\mu(G)$
\citep{RobbinSalamon1993,SalamonZehnder1992}.
\end{proof}

\begin{theorem}[Excursions can be removed]\label{thm:remove}
Let $M\in\Sp(2n)$ be semisimple with all eigenvalues on the unit circle and $1\notin\sigma(M)$ (the last
condition is needed only for $\muCZ$ to be defined; the construction does not use it). Then
every homotopy class of paths from $I$ to $M$ (with fixed end points) contains a path $W'$ with
$\sigma(W'(t))\subset S^1$ for all $t$. Consequently, for every path $W$ from $I$ to $M$ there is a
contractible periodic symplectic frame $C$ with $C(0)=I$ such that all eigenvalues of $C(t)W(t)$ lie on the unit
circle for every $t$.
\end{theorem}
\begin{proof}
The first statement uses the Krein normal form of $M$ and $\pi_1(\Sp(2n))\cong\mathbb Z$; the proof is in
Appendix~\ref{app:proofs}. For the second, take $W'$ in the homotopy class of $W$ and set
$C(t)=W'(t)W(t)^{-1}$. Then $C(0)=C(T)=I$, the loop $C$ is contractible because $W'$ and $W$ are
homotopic with fixed end points, and $C(t)W(t)=W'(t)$.
\end{proof}

\begin{remark}[What the transient excursions measure]\label{rem:2006}
For an orbit whose transverse monodromy is semisimple and elliptic, Theorems~\ref{thm:loop}
and~\ref{thm:remove} separate the intra-period eigenvalue motion into a part that a contractible
symplectic frame can remove (every excursion off the unit circle) and a part that no contractible
symplectic frame can change. For fixed end points the latter is the relative homotopy class of the
transverse path, which is characterized by the CZ index, the signed count of passages through $1$; the
index does not, of course, contain all dynamical information about the orbit. The frame achieving this
is in general neither orthogonal nor realizable by rotating physical axes. Interior passages through
$-1$, or excursions into quadruples, do not enter the crossing formula for the given path; an end-point
multiplier $-1$ is preserved by periodic frames and becomes a degeneracy at $+1$ for the double cover. The
same orbit may therefore look transiently unstable in one frame and not in another, while the amount of
error amplification, measured by singular values, is frame independent among orthogonal frames
(Proposition~\ref{prop:growth}). Fig.~\ref{fig:sp2} shows the complementary point: an excursion through
$+1$ leaves a signed count that cannot be removed; a frame can only move it, for instance into a passage
through $W=I$.
\end{remark}

\begin{example}[Earth--Moon DRO]
Fig.~\ref{fig:dro} illustrates the three statements on a planar distant retrograde orbit of the
Earth--Moon CR3BP whose monodromy has all eigenvalues on the unit circle. Expressing the errors in
synodic axes gives a largest intra-period eigenvalue modulus of $19.6$; in RIC axes, $9.4$; in the
Floquet frame the eigenvalues stay on the unit circle. The STM norm, by contrast, is identical in
synodic and RIC axes and reaches $45$ at $t=T$, although the monodromy is spectrally stable. An inertial
frame is not periodic for this orbit (the orbit is not closed in inertial space); the transformation
formula of Proposition~\ref{prop:frame} still applies, but its conclusion about the end-point spectrum
does not, and at $t=T$ the largest eigenvalue modulus is $3.29$ instead of $1$.
The Floquet frame used here is that of the full $6\times6$ STM, whose monodromy has a $2\times2$ Jordan
block at the eigenvalue $1$ (energy--period shear); its periodic factor $P(t)$ removes all excursions
but need not be contractible. Theorem~\ref{thm:remove} is the statement for the reduced, semisimple
transverse monodromy, where a contractible frame always exists. In canonical coordinates $(q,p)$ the
intra-period eigenvalues are those of the synodic axes, while $\|M\|_2=27.6$ instead of $45$; the
qualitative statements are unchanged.
\end{example}

\section{Computing the index from crossings}\label{sec:compute}

The crossing formula~\eqref{eq:rs} requires every crossing to be found and its crossing form to be
evaluated. For orbits of the CR3BP a transverse path typically has $10$--$20$ crossings per period
(Fig.~\ref{fig:crossings}), some of them separated by less than $10^{-3}T$, and two crossings of equal
sign that lie between two samples are invisible to the sign of $\det(W-I)$: the count is then wrong by
$\pm2$ while the parity rule still holds. This section gives a formula for the contribution of a
whole time interval that needs neither the location nor the number of the crossings in it, together
with a scalar test that excludes the $\pm2$ error. Throughout, $\Psi:[a,b]\to\Sp(2n)$ is a $C^1$ path
with $\dot\Psi=JS\Psi$, $S$ symmetric, and
\[
\begin{aligned}d(t)&=\det\big(\Psi(t)-I\big),\\ h_y(t)&=y^\top\operatorname{adj}\big(\Psi(t)-I\big)\,J\,y,\quad y\in\mathbb R^{2n},\end{aligned}
\]
where $\operatorname{adj}$ is the adjugate (transposed cofactor matrix). We write $\sgn0=0$ and
$\Sigma_1=\{W\in\Sp(2n):\dim\ker(W-I)=1\}$.

\subsection{The adjugate at a corank-one point}

\begin{lemma}[Adjugate at a corank-one point]\label{lem:adj}
Let $W\in\Sigma_1$ with $\ker(W-I)=\mathbb Rv$. Then
\begin{enumerate}
\item[(i)] $(Jv)^\top W=(Jv)^\top$, i.e.\ $\ker(W-I)^\top=\mathbb R\,Jv$;
\item[(ii)] $\operatorname{adj}(W-I)=c\,v\,(Jv)^\top$ for a unique $c\neq0$;
\item[(iii)] $h_y(W)=c\,(v^\top y)^2$ for every $y$;
\item[(iv)] if $W=\Psi(t_0)$, then $d'(t_0)=c\,v^\top S(t_0)\,v$.
\end{enumerate}
\end{lemma}
\begin{proof}
(i) From $W^\top JW=J$ we get $JW=W^{-\top}J$, so $v^\top JW=(W^{-1}v)^\top J=v^\top J$; transpose and
use $J^\top=-J$. (ii) $A=W-I$ has rank $2n-1$, so $\operatorname{adj}A$ has rank one, and
$A\operatorname{adj}A=\operatorname{adj}A\,A=\det A\,I=0$. Hence the columns of $\operatorname{adj}A$ lie in
$\ker A=\mathbb Rv$ and its rows in $\ker A^\top=\mathbb R\,Jv$. (iii)
$\operatorname{adj}(A)J=c\,v\,v^\top J^\top J=c\,vv^\top$. (iv) By Jacobi's formula,
$d'(t_0)=\tr\big(\operatorname{adj}A\,\dot\Psi(t_0)\big)=c\,(Jv)^\top JS\Psi v=c\,v^\top J^\top JSv=c\,v^\top Sv$.
\end{proof}

Part (iv) says that at a simple crossing the sign of the crossing form $v^\top Sv$ is the sign of
$d'$ multiplied by $\sgn c$. Part (iii) says that $\sgn c$ can be read off from \emph{any} vector
$y$ that is not orthogonal to the kernel, without computing the kernel. No assumption on the Jordan
structure of the eigenvalue $1$ is needed. When the eigenvalue $1$ has algebraic multiplicity two
(the generic case on $\Sigma_1$), $c$ has a normal-form meaning:
\begin{equation}\label{eq:csign}
\sgn c=(-1)^{h_+(W)}\,\sgn s,
\end{equation}
where $h_+(W)$ is the number of eigenvalues of $W$ in $(1,\infty)$ and $s$ is the parabolic sign of
the eigenvalue-$1$ block in the normal form $\begin{pmatrix}1&s\\0&1\end{pmatrix}$ of
\citet{Gutt2014NF} (Appendix~\ref{app:conv}). In $\Sp(2)$, $\sgn s$ distinguishes the two nappes of
the cone $\{\tr W=2\}$.

\subsection{The interval formula}

\begin{theorem}[Interval sign-change formula]\label{thm:interval}
Let $\Psi\in C^1([a,b],\Sp(2n))$ satisfy
\begin{enumerate}
\item[\textup{(H1)}] $\dim\ker(\Psi(t)-I)\le1$ for all $t\in[a,b]$, and
\item[\textup{(H2)}] there is $y\in\mathbb R^{2n}$ with $h_y(t)\neq0$ for all $t\in[a,b]$.
\end{enumerate}
Then, with $\kappa=\sgn h_y$ (constant on $[a,b]$),
\[
\muRS\big(\Psi|_{[a,b]}\big)=\kappa\,\frac{\sgn d(b)-\sgn d(a)}{2},
\]
where $d(a)$ or $d(b)$ may vanish. In particular the contribution of $[a,b]$ to the index is
determined by three signs.
\end{theorem}
\begin{proof}[Proof for regular crossings]
Suppose $d(a)d(b)\neq0$ and all crossings $t_1<\dots<t_r$ in $(a,b)$ are regular. They are simple by
(H1). By Lemma~\ref{lem:adj}, $h_y(t_i)=c_i(v_i^\top y)^2$, so $\sgn c_i=\kappa$ for all $i$, and
$d'(t_i)=c_i\,v_i^\top Sv_i\neq0$. Thus the zeros of $d$ are exactly the crossings, all simple, the
signs of $d'(t_i)$ alternate, and $\sum_i\sgn d'(t_i)=\tfrac12(\sgn d(b)-\sgn d(a))$. By
\eqref{eq:rs}, $\muRS=\sum_i\sgn(v_i^\top Sv_i)=\kappa\sum_i\sgn d'(t_i)$. The general case (irregular
crossings, end points on $\Sigma_1$) is proved in Appendix~\ref{app:proofs}.
\end{proof}

\begin{corollary}[Equal-sign pairs]\label{cor:pair}
Let $t_1<t_2$ be consecutive crossings, both simple and regular, with crossing forms of the same sign.
Then $h_y$ has a zero in $[t_1,t_2]$ for every $y$. Such a pair contributes $\pm2$ to the index while
$d$ has the same sign before $t_1$ and after $t_2$; it cannot occur inside an interval that satisfies
\textup{(H2)}.
\end{corollary}
\begin{proof}
The zeros $t_1,t_2$ of $d$ are simple and consecutive, so $\sgn d'(t_1)=-\sgn d'(t_2)$. With equal
crossing-form signs, Lemma~\ref{lem:adj}(iv) gives $\sgn c_1=-\sgn c_2$, and by (iii)
$h_y(t_1)h_y(t_2)\le0$.
\end{proof}

In $\Sp(2)$ an equal-sign pair is a passage through both nappes of the cone $\{\tr W=2\}$, i.e.\ a
rotation that winds once around the vertex $W=I$; this is how an elliptic block gains $+2$ per turn
(Fig.~\ref{fig:sp2}). In $\Sp(4)$ a second mechanism exists: two different eigenvalue pairs cross $1$
in quick succession. Then $\sgn c$ changes because, by~\eqref{eq:csign}, the other pair has entered or
left the positive hyperbolic set, although $\sigma_{2n-1}(\Psi-I)$ stays bounded away from zero.
Only (H2) detects this case.

\begin{corollary}[Global formula]\label{cor:global}
Let $\Psi:[0,T]\to\Sp(2n)$ be $C^1$ with $\Psi(0)=I$, $S(0)$ non-degenerate and $\Psi(T)\notin\Sigma$.
Let $0<\tau_0<\tau_1<\dots<\tau_K=T$ be such that $\Psi(t)-I$ is invertible on $(0,\tau_0]$ and each
$[\tau_{k-1},\tau_k]$ either satisfies \textup{(H1)}--\textup{(H2)} with some $y_k$ (type A) or contains
exactly one crossing $t_k^\ast$, which is regular and lies in the open interval $(\tau_{k-1},\tau_k)$
(type B). Assume in addition that $\Psi(\tau_k)\notin\Sigma$ for all $k$. Then
\begin{align*}
\muCZ(\Psi)=\tfrac12\sign S(0)&+\sum_{k\in A}\kappa_k\,\frac{\sgn d(\tau_k)-\sgn d(\tau_{k-1})}{2}\\
&+\sum_{k\in B}\sign\big(S(t_k^\ast)|_{\ker(\Psi(t_k^\ast)-I)}\big).
\end{align*}
\end{corollary}
\begin{proof}
Catenation of the Robbin--Salamon index \citep{RobbinSalamon1993}, with~\eqref{eq:rs} on $[0,\tau_0]$
and on type-B intervals, and Theorem~\ref{thm:interval} on type-A intervals.
\end{proof}

\subsection{Algorithm}

Corollary~\ref{cor:global} leads to the following procedure for a transverse path $W$ of a CR3BP orbit.
\begin{enumerate}
\item[1.] Compute $S(0)=-\tfrac12\big(J\dot W(0)+(J\dot W(0))^\top\big)$ and the start term
$\tfrac12\sign S(0)$.
\item[2.] Sample $W$ on a uniform grid $t_0=\epsilon<t_1<\dots<t_N=T$ ($\epsilon=10^{-6}T$). At each node
store $\sgn d$, the singular values of $W-I$ and the right singular vector $v_{\min}$ belonging to
$\sigma_{\min}$.
\item[3.] On each subinterval $[t_{k-1},t_k]$ take $y=v_{\min}$ at the end with the smaller
$\sigma_{\min}$ and check, at both ends, $\sigma_{2n-1}(W-I)>\tau_2$ (sampled (H1)) and equal signs of
$h_y$ (sampled (H2)). If both checks pass, add $\sgn h_y\,(\sgn d(t_k)-\sgn d(t_{k-1}))/2$;
otherwise bisect. If the checks still fail at the maximum depth, or once the total bisection
budget is exhausted (then for every remaining interval that fails the checks), the formula is applied
with the end-point value of $h_y$ and the interval is flagged as unresolved; the number and total length
of flagged intervals, including those flagged after the budget is exhausted, are reported with every
index. Contributions assigned on flagged intervals are heuristic estimates, not consequences of
Theorem~\ref{thm:interval}; an output containing flagged intervals is therefore a provisional index
estimate and is checked against the separate crossing-form computation. Conversely, an output without
flagged intervals is not certified either: the checks that it passed were made at the grid nodes
only.
\item[4.] Verify the parity rule $\sgn\det(I-W(T))=(-1)^{n-\muCZ}$.
\end{enumerate}
Step 3 uses the scalar $h_y$ only; no crossing is located and no eigenvector of a crossing is
needed. Two remarks bound what the procedure guarantees. First, the checks in step 3 are made at the
nodes only: a double sign change of $h_y$ inside one subinterval is not seen. Each undetected pair
contributes $\pm2$ (Corollary~\ref{cor:pair}); several such pairs give an even error, possibly zero, and
none is detected by the parity rule. A certified version
replaces the sampled checks by bounds on the variation of $W$ over each subinterval
(Weyl's inequality for $\sigma_{2n-1}$ and a perturbation bound for the adjugate); with rigorous
enclosures of $W$ this becomes a computer-assisted proof, which is left to future work. Second,
intervals on which $\sgn d$ is equal at both ends and $\sigma_{\min}(W-I)/\sigma_{\max}(W-I)>0.05$ are
accepted without checks, for speed, and so are intervals with equal $\sgn d$ near the start, where
$\sigma_{\max}(W-I)<0.1$. The cost of these simplifications is quantified in Sections~\ref{sec:bench}
and~\ref{sec:rho}. The parameters used are $\tau_2=10^{-3}\min\{1,\sigma_{\max}(W-I)\}$, a maximum
depth of $10$ bisections per grid interval and a total budget of $6\times10^{4}$ bisections. For the
start, the smooth CR3BP variational flow gives $W(t)-I=tJS(0)+O(t^2)$, so $\det(W(t)-I)$ has the sign of
$\det S(0)$ and no crossing occurs on $(0,\epsilon]$ for sufficiently small $\epsilon$ when $S(0)$ is
non-degenerate. The implementation checks that $\sgn d(\epsilon)=\sgn\det S(0)$; this end-point sign check
is a consistency test, not a certification that $(0,\epsilon]$ contains no crossing, and a failure would
require a smaller $\epsilon$.

\begin{figure*}[t]
\centering
\includegraphics[width=\textwidth]{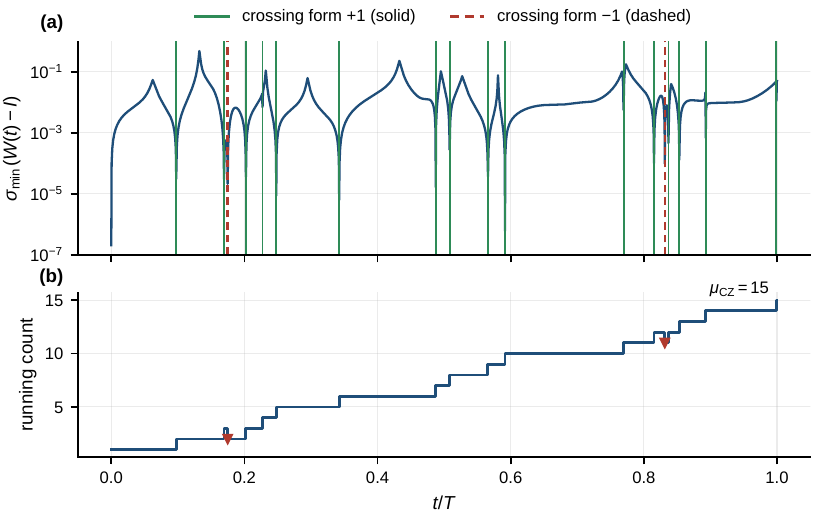}
\caption{Crossing structure of one benchmark orbit (Jupiter--Europa, $x$-axis-symmetric branch from
LPO2$^3$, $\Gamma=3.00302231$, data of \citet{Moreno2024}). (a) $\sigma_{\min}(W(t)-I)$ with the 18
crossings: solid lines for crossing form $+1$, dashed lines for $-1$; the last crossing is at
$t=0.9991\,T$. (b) Running crossing-form count (triangles mark the two negative crossings), starting from $\tfrac12\sign S(0)=1$. The crossings at $0.169T$ and $0.175T$ have opposite
signs and cancel; $\muCZ=1+16-2=15$, equal to the published value}
\label{fig:crossings}
\end{figure*}

\section{Degenerate end points and index transfer along families}\label{sec:family}

The index is defined only when $W(T)\notin\Sigma$. Near a bifurcation through the eigenvalue $1$,
$\sigma_{\min}(W(T)-I)\to0$ and every method that evaluates the index on the orbit itself becomes
ill-conditioned: on the benchmark, three of the four published indices that are not reproduced
(two disagreements and one undecided case) belong to orbits within $6\times10^{-6}$ in $\Gamma$ of a
degenerate orbit. This section shows how
the index behaves at and near such orbits, using only the end-point monodromy.

\begin{theorem}[Paths ending on $\Sigma_1$]\label{thm:degen}
Let $\Psi:[0,T]\to\Sp(2n)$ be continuous, $\Psi(0)=I$, $\Psi(T)\in\Sigma_1$ with kernel $\mathbb Rv$, and
$\varepsilon=\sgn h_v(\Psi(T))\in\{\pm1\}$. Then
\begin{enumerate}
\item[(a)] $\muRS(\Psi)\in\mathbb Z+\tfrac12$;
\item[(b)] there is $\delta>0$ such that every continuous $\tilde\Psi$ with $\tilde\Psi(0)=I$,
$\sup_t\|\tilde\Psi(t)-\Psi(t)\|<\delta$ and $\tilde\Psi(T)\notin\Sigma$ satisfies
\[
\muCZ(\tilde\Psi)=\muRS(\Psi)+\tfrac12\,\varepsilon\,\sgn\det\big(\tilde\Psi(T)-I\big);
\]
\item[(c)] both values $\muRS(\Psi)\pm\tfrac12$ occur; the larger one occurs exactly on the side
$\varepsilon\det(\tilde\Psi(T)-I)>0$.
\end{enumerate}
\end{theorem}
The proof is in Appendix~\ref{app:proofs}. That the Robbin--Salamon index of a degenerate path lies
halfway between the indices of nearby non-degenerate paths is known in substance
\citep{RobbinSalamon1993,Long2002,Gutt2014GCZ}; what Theorem~\ref{thm:degen} adds is the side rule in terms of the
computable sign $\varepsilon$, which requires no normal form.

Consider now a family of periodic orbits with parameter $s$, transverse paths
$\Psi_s:[0,T_s]\to\Sp(2n)$ in a frame that depends continuously on the orbit, continuous in $(s,t/T_s)$,
and $C^1$ end-point path $F(s)=\Psi_s(T_s)$. The parameter must be regular along the family; the
initial coordinate $x_0$ or pseudo-arclength serves, whereas $\Gamma$ fails at turning points (see
Remark~\ref{rem:fold}).

\begin{theorem}[Index jumps along a family]\label{thm:jump}
If $F$ satisfies \textup{(H1)} and \textup{(H2)} on $[s_a,s_b]$ with $\kappa=\sgn h_y(F(s))$, then
for $s_a\le s_1<s_2\le s_b$
\[
\muRS(\Psi_{s_2})-\muRS(\Psi_{s_1})=\kappa\,\frac{\sgn\det(F(s_2)-I)-\sgn\det(F(s_1)-I)}{2}.
\]
Across a single transverse passage of $F$ through $\Sigma_1$ the index jumps by $\pm1$; at a tangency
without sign change of $\det(F-I)$ it does not jump; a degenerate member has
$\muRS=\muCZ(\Psi_{s_1})-\tfrac12\kappa\sgn\det(F(s_1)-I)$.
\end{theorem}
\begin{proof}
$H(r,\tau)=\Psi_{s(r)}(\tau T_{s(r)})$, $s(r)=s_1+r(s_2-s_1)$, is a continuous map of the square. Its
edge $\tau=0$ is the constant $I$, which has index $0$; its edge $\tau=1$ is $F|_{[s_1,s_2]}$.
Homotopy invariance and catenation give
$\muRS(\Psi_{s_2})=\muRS(\Psi_{s_1})+\muRS(F|_{[s_1,s_2]})$ (Lemma~\ref{lem:square}), and
Theorem~\ref{thm:interval} applied to $F$ evaluates the last term.
\end{proof}

Theorem~\ref{thm:jump} is a one-parameter statement in $s$; it does not depend on how many crossings
each $\Psi_s$ has in $t$. It transfers the index from a well-conditioned member $s_1$ to an
ill-conditioned member $s_2$ arbitrarily close to the degenerate orbit, using the signs of
$\det(F-I)$ and of one scalar $h_y$ on the end-point path only.

\begin{corollary}[Elliptic to positive hyperbolic]\label{cor:bif}
Suppose $F(s_0)$ has the eigenvalue $1$ with algebraic multiplicity two and geometric multiplicity
one, that on one side of $s_0$ the corresponding pair is elliptic and on the other positive
hyperbolic, and that the rest of the spectrum stays away from $1$. Then
\[
\muCZ(\text{hyp.\ side})-\muCZ(\text{ell.\ side})=-\sgn s,
\]
where $s$ is the parabolic sign of $F(s_0)$, independently of the other eigenvalues.
\end{corollary}
\begin{proof}
For $W\notin\Sigma$, $\sgn\det(W-I)=(-1)^{h_+(W)}$: an elliptic pair contributes $2-2\cos\theta>0$, a
positive hyperbolic pair $2-\lambda-\lambda^{-1}<0$, negative hyperbolic pairs and quadruples positive
factors. With $h_F$ the number of eigenvalues in $(1,\infty)$ outside the transiting pair, $\sgn\det(F-I)$
is $(-1)^{h_F}$ on the elliptic side and $-(-1)^{h_F}$ on the hyperbolic side, and
$\kappa=(-1)^{h_F}\sgn s$ by~\eqref{eq:csign}. Theorem~\ref{thm:jump} gives
$\kappa(-(-1)^{h_F}-(-1)^{h_F})/2=-\sgn s$.
\end{proof}

In $\Sp(2)$ an elliptic block with total rotation angle $\theta\in(2\pi k,2\pi(k+1))$ has index $2k+1$.
If the pair reaches $1$ as $\theta\downarrow2\pi k$, the hyperbolic side has index $2k$ ($s>0$); if it
reaches $1$ as $\theta\uparrow2\pi(k+1)$, it has $2k+2$ ($s<0$). Thus $\sgn s$ records from which side
of the unit circle the eigenvalues arrive at $1$. \citet{Aydin2025arXiv} tracks index changes along
families in the same way and determines the direction of the jump from the Krein signature of the
colliding multipliers. The Krein signature is read from eigenvectors of the colliding multipliers on the
elliptic side of the passage. Theorem~\ref{thm:jump} provides the corresponding statement for an
arbitrary corank-one passage in terms of an eigenvector-free scalar, evaluated on the end-point matrices
themselves on either side and at the degenerate member, together with a proof, and
Theorem~\ref{thm:degen} gives the half-integer value at the degenerate member.

\begin{figure*}[t]
\centering
\includegraphics[width=\textwidth]{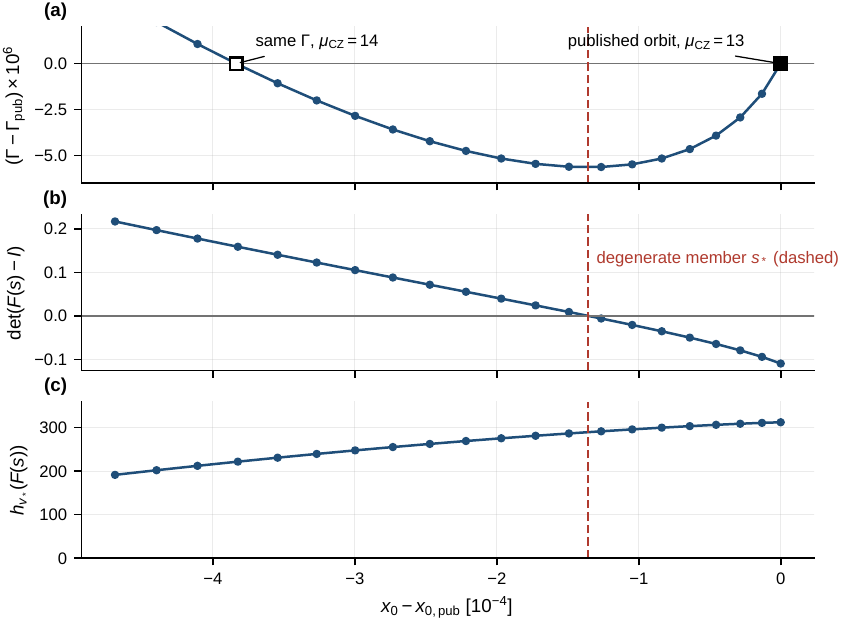}
\caption{The family through benchmark row 86 (Jupiter--Europa, $xz$-symmetric branch from the third
cover of $g$-LPO1, published $\Gamma_{\rm pub}=3.0027677$, published index $14$), followed by
pseudo-arclength continuation and plotted against $x_0$. (a) $\Gamma$ has a turning point at
$\Gamma^\ast=\Gamma_{\rm pub}-5.62\times10^{-6}$. (b) $\det(F(s)-I)$ changes sign at the same member
$s_\ast$ (dashed vertical line). (c) $h_{v_\ast}$, with $v_\ast$ the kernel vector at $s_\ast$, keeps its sign, so
Theorem~\ref{thm:jump} applies with $\kappa=+1$ and predicts the jump $13\to14$ from right to left.
The published initial condition (filled square, $|x_0-x_{0,\rm pub}|=2\times10^{-8}$) has index 13 by
direct count; the orbit of the same family with the same $\Gamma$ on the other side of the turning
point (open square, $x_0-x_{0,\rm pub}=-3.84\times10^{-4}$) has index 14, the published value}
\label{fig:family}
\end{figure*}

\begin{remark}[Turning points of the energy]\label{rem:fold}
If $W(T)\notin\Sigma$, the orbit lies on a smooth family that is locally parametrized by the energy
(the cylinder theorem; \citealp{MeyerHallOffin2009}). Hence at a turning point of $\Gamma$ along a
family the end point lies on $\Sigma$. If $\det(F-I)$ changes sign there, the two orbits of the family
that have the same $\Gamma$ on either side of the turning point have indices that differ by one.
An orbit specified only by its Jacobi constant is then ambiguous, and so is its index; the initial
condition must be given as well. Fig.~\ref{fig:family} shows such a case from the benchmark.
\end{remark}

\section{Numerical methods and results}\label{sec:numerics}

All computations use the spatial CR3BP in the synodic frame with the transverse frame of
\citet{Moreno2024}, integration by DOP853 (relative tolerance $10^{-13}$) of the state and the
$6\times6$ STM, and symmetric differential correction. A large language model was used in preparing
this work; its use is described in Section~\ref{sec:llm}. The code is described in
Appendix~\ref{app:repro}.

\subsection{Methods and validation}\label{sec:methods}
\subsubsection{Synthetic paths}\label{sec:synthetic}
The algebraic identities behind Lemma~\ref{lem:adj}, equation~\eqref{eq:csign} and
Corollary~\ref{cor:bif} were checked symbolically (SymPy, 44 checks). The theorems were then tested
on random paths whose indices are known independently from crossing-form counts on fine grids.
\begin{itemize}
\item Theorem~\ref{thm:interval} with Corollary~\ref{cor:global}: 60 random Hamiltonian paths in $\Sp(4)$
and $\Sp(6)$ (147 crossings). On a deliberately coarse 60-point grid with bisection where the
sampled checks fail, the formula reproduced all 60 indices; a naive crossing count on the same grid was
wrong by $\pm2$ on 2 paths.
\item Corollary~\ref{cor:pair}: two blocks crossing $1$ at times $t_1<t_2$ with gaps
$t_2-t_1\in\{0.2,10^{-2},10^{-4}\}$; in every case with net contribution $\pm2$ and equal $\sgn d$ at
both ends, $h_y$ changed sign between the crossings.
\item Theorem~\ref{thm:jump}: 80 non-autonomous families $\Psi_s(t)=\exp(tJA(s))\exp(\beta(t)JB)$ in
$\Sp(2)$ and $\Sp(4)$. All 223 sign changes of $\det(F(s)-I)$ at which (H1) and (H2) held gave the
predicted jump (82 in $\Sp(2)$, 141 in $\Sp(4)$; both signs occur).
\item Theorem~\ref{thm:degen}: at each degenerate member, six random perturbations; 1338 of 1338 indices
agreed with the side rule, and $\muRS$ was a half-integer in every case.
\item Corollary~\ref{cor:bif}: six $\Sp(2)$ families through a parabolic point,
$s\in\{\pm1,\pm3,\pm5\}$; all six jumps equal $-\sgn s$.
\end{itemize}

\subsubsection{Use of large language models}\label{sec:llm}
A large language model (Claude, Anthropic) was used to assist
with drafting and editing the text, writing and cross-checking the analysis code (including the
independent MATLAB/Octave implementation), and searching the literature. All derivations, numerical
results and references were checked by the author, who takes full responsibility for the content.

\subsection{Benchmark}\label{sec:bench}
The benchmark consists of all orbits with an integer index in the supplementary tables
of \citet{Moreno2024} for the Jupiter--Europa (JE) and Saturn--Enceladus (SE) systems, excluding rows
marked as birth--death points and degenerate planar end points, together with the six halo--polar orbits and the two 7-fold cover rows
of its appendix: 175 orbits and 187 published indices. The tabulated initial data were refined with
the published $\Gamma$ imposed; an orbit counts as \emph{identified} if
$|\Gamma-\Gamma_{\rm pub}|<10^{-7}$ and $|x_0-x_{0,\rm pub}|<10^{-4}$. The thresholds reflect the precision of the tables:
$\Gamma$ is mostly tabulated to eight decimals, and $10^{-4}$ in $x_0$ exceeds every difference between
refined and tabulated $x_0$ on identified orbits (median $6.5\times10^{-8}$, maximum $8.4\times10^{-5}$) while separating the two orbits of equal $\Gamma$ at the turning
point of row 86 ($3.8\times10^{-4}$, Section~\ref{sec:near}). The other tabulated components of identified
orbits agree with median differences below $10^{-6}$. On identified orbits the closure
error is at most $1.0\times10^{-7}$. Every index was computed by the crossing-form count with three
independent checks (doubled sampling and two fixed-end-point homotopies) and the parity rule, and
recomputed with the sign-change formula of Section~\ref{sec:compute} (these checks share the transverse
frame and the integrator; the MATLAB/Octave reimplementation of Appendix~\ref{app:repro}, with a different
integrator, reproduces Figs.~\ref{fig:sp2}--\ref{fig:family}). To test the dependence on the integrator, all 187
indices were recounted from the refined initial conditions with an implicit Radau method (relative
tolerance $10^{-12}$) on a grid of 4000 points per period; all agree. The sign-change formula was run on a grid of 1500 points per period. The start check
$\sgn d(\epsilon)=\sgn\det S(0)$ passed on all orbits. Of the 153 orbits run in the default mode, 118 had
some short intervals flagged at the bisection limit (among these, median total flagged length
$4.2\times10^{-4}T$, maximum $0.056T$; per-orbit values are given in the supplementary data). The other 22 orbits were run in an experimental mode in which the sampled checks are
replaced by first-order numerical bounds on the variation of the computed path (not validated
enclosures; integration and rounding errors are not bounded); these bounds accepted only part of the
period (all of it for one orbit), and the remaining intervals were treated as flagged. The sign-change
estimates, including the heuristic contributions on flagged intervals, agree with the reference
crossing-form counts on all 187 indices; this agreement is not a rigorous certification of the
benchmark.

\begin{table*}[t]\centering\small\setlength{\tabcolsep}{4.5pt}
\caption{Benchmark against the published indices of \citet{Moreno2024}. ``Identified'': refined orbit
matches the tabulated $\Gamma$ and $x_0$. ``Indices reproduced'': number of published indices in the group reproduced on identified
orbits, over all published indices in the group (the cover rows list seven indices each)}\label{tab:bench}
\begin{tabular}{@{}llcccl@{}}
\toprule
System & Family (as tabulated) & orbits & identified & indices reproduced & Note\\
\midrule
JE & $g$-LPO1 & 10 & 10 & 10/10 & Note~\ref{tabrem:x0}\\
JE & DPO & 10 & 9 & 8/10 & \\
JE & LPO2 & 9 & 8 & 8/9 & \\
JE & DRO & 9 & 9 & 9/9 & \\
JE & LPO2$^3$ branch ($xz$) & 13 & 13 & 13/13 & \\
JE & LPO2$^3$ to DRO$^5$ ($x$-axis) & 14 & 13 & 13/14 & \\
JE & $g$-LPO1$^3$ branch ($x$-axis) & 12 & 12 & 12/12 & \\
JE & $g$-LPO1$^3$ branch ($xz$) & 13 & 13 & 12/13 & \\
SE & $g$-LPO1 & 8 & 8 & 8/8 & \\
SE & DPO & 7 & 7 & 7/7 & \\
SE & LPO2 & 7 & 7 & 7/7 & \\
SE & DRO & 7 & 7 & 7/7 & \\
SE & Purple 14/15 ($xz$) & 11 & 11 & 11/11 & \\
SE & Red 15 ($x$-axis) & 13 & 13 & 13/13 & \\
SE & Blue 15/14 ($x$-axis) & 11 & 11 & 11/11 & \\
SE & Green 14/13 ($xz$) & 13 & 13 & 12/13 & \\
SE & Halo--polar family & 6 & 6 & 6/6 & \\
SE & Halo--polar covers $k=1,\dots,7$ & 2 & 2 & 13/14 & \\
\midrule
Total & & 175 & 172 & 180/187 & Note~\ref{tabrem:totals}\\
\midrule
\multicolumn{6}{@{}l}{Notes:}\\
\multicolumn{6}{@{}l}{\refstepcounter{tabrem}\label{tabrem:x0}\thetabrem. One row identified with an emended $x_0$, not confirmed by the}\\
\multicolumn{6}{@{}l}{\phantom{1. }original authors (see text).}\\
\multicolumn{6}{@{}l}{\refstepcounter{tabrem}\label{tabrem:totals}\thetabrem. Published indices 187; on identified orbits 184; agreements 180;}\\
\multicolumn{6}{@{}l}{\phantom{1. }disagreements 3; undecided 1; indices of unidentified orbits 3.}\\
\bottomrule
\end{tabular}
\end{table*}

Table~\ref{tab:bench} summarizes the result: 172 of the 175 orbits are identified, and on these 180
of 184 published indices are reproduced. These indices are the reference crossing-form counts; they do
not involve the heuristic contributions of flagged intervals. Three orbits are not identified: two rows at the start of
the JE DPO and LPO2 families are reached only with $|\Delta\Gamma|\approx8\times10^{-6}$ (their computed
indices nevertheless equal the published ones), and one row lists an $x_0$ that is inconsistent with its
neighbours and with its $\Gamma$; the orbit refined from it is a different orbit, and its index is not
compared. Identification uses the published initial data, except for the first JE $g$-LPO1 row, which lists
$x_0=1.022629$, inconsistent with its $\Gamma$. For this row we use the emended value $x_0=1.0022629$, a
proposed correction of an apparent typographical error that has not been confirmed by the original
authors; it is marked in Table~\ref{tab:bench} and in the supplementary data. With the tabulated
$\dot y_0=0.10284894$, the tabulated $x_0$ gives $\Gamma=2.99307$ instead of $3.01142113$, and no periodic
orbit with this $x_0$ is found near the tabulated period, whereas the emended value gives
$\Gamma=3.0114212$ and, after correction with $x_0$ held fixed, reproduces the tabulated $\dot y_0$ to
$10^{-7}$ and the tabulated period to its five decimals. We informed the authors of \citep{Moreno2024} of
this entry on 18 November 2026 and had not received a response on this point at the time of writing.
Excluding this row, 179 of 183 published indices are reproduced, and no conclusion of the paper depends
on it. Of the four remaining published indices, three disagree with ours and one cannot be decided at
the precision of the tables:
\begin{itemize}
\item two orbits that lie within $\Delta\Gamma\le5.7\times10^{-6}$ of a degenerate orbit (rows 18 and
86), discussed in Section~\ref{sec:near};
\item row 162, whose distance $5.4\times10^{-10}$ in $\Gamma$ from a degenerate orbit is below the rounding of
the tabulated $\Gamma$; both neighbouring indices are legitimate there (Section~\ref{sec:near}), so this
row is counted as undecided rather than as a disagreement;
\item the 6-fold cover of the halo--polar orbit at $\Gamma=3.0000348143579023$, published $18$, computed
$20$. The orbit is elliptic--elliptic with rotation fractions $a=0.342902$, $b=0.171397$. The iteration
formula $\muCZ(k)=\sum_j\big(2\lfloor k\alpha_j\rfloor+1\big)$ with $\alpha=(1+a,b)$ \citep{Long2002}
reproduces all other published covers of both cover rows and gives $\muCZ(6)=20$, because $6b=1.028>1$.
Here $a,b\in(0,1)$ are the rotation numbers of the two elliptic pairs of the monodromy, each taken as
$\theta/2\pi$ for the eigenvalue $e^{i\theta}$ of positive Krein signature (in the $\Omega$ convention of
the computations). They determine the lifts $\alpha_1=m_1+a$, $\alpha_2=m_2+b$ only up to integers $m_j$, and
$\muCZ(k)=2k(m_1+m_2)+2\lfloor ka\rfloor+2\lfloor kb\rfloor+2$ depends only on $m_1+m_2$. The directly
counted index of the simple orbit, $\muCZ(1)=4$, fixes $m_1+m_2=1$, so the representative
$\alpha=(1+a,b)$ may be used. The index of the 6-fold cover was also counted directly on the 6-fold path,
so the formula serves as an independent check.
The published value $18$ is what the formula gives if the jump of $\lfloor kb\rfloor$ at $k=6$ is omitted;
the published 7-fold value, $22$, does include that jump. It also coincides with the 6-fold entry of the
other cover row, $\Gamma=3.000034706955895$, where $18$ is consistent with the formula.
\end{itemize}
The number of crossings per orbit was between $0$ and $20$ (median $12$).

\subsection{Comparison with $\rho$-winding}\label{sec:rho}
The indices of \citet{Moreno2024} and \citet{Aydin2023arXiv} were computed by a different method. It rests on
the polar formula of \citet[Proposition~10 and Corollary~11 of the arXiv version]{Gutt2014GCZ}: if the
path is extended by a segment that stays in $\Sp^\ast(2n)=\{A:\det(A-I)\neq0\}$ and ends at a standard
base matrix $W^{+}=-I$ or $W^{-}=\mathrm{diag}(2,-1,\dots,-1,\tfrac12,-1,\dots,-1)$, then $\muCZ$ is the
winding number of $\rho_{\rm pol}^2$ along the extended path, where $\rho_{\rm pol}$ is the complex
determinant of the orthogonal polar factor (Appendix~\ref{app:conv}). The implementation
\citep{vanKoertCZcode} computes the polar factor from the singular value decomposition, constructs the
extension by moving elliptic and negative hyperbolic eigenvalues to $-1$ and a remaining positive
hyperbolic pair to the eigenvalues $2,\tfrac12$ while interpolating the eigenbasis towards a normal form,
checks numerically that the added segment does not meet $\Sigma$, and returns the total change of
$\arg\rho_{\rm pol}$ divided by $\pi$, rounded to the nearest integer; we call this $\rho$-winding. We
read these steps from the source code at the cited commit. We applied the authors' public implementation \citep{vanKoertCZcode} (function
\texttt{get\_index\_sympl\_path}, commit \texttt{287d781}, with the parameters of their CR3BP example)
and our sign-change formula to the \emph{same} transverse paths of 55 benchmark orbits (every third
identified single-cover orbit), at several sampling densities $N$ per period. Times include the
evaluation of $W$ on the grid from the dense output of the integrator (Python, one core).

\begin{table}[t]\centering\small
\caption{$\rho$-winding \citep{vanKoertCZcode} and the sign-change formula (Algorithm of
Section~\ref{sec:compute}) on the same transverse paths of 55 benchmark orbits. ``Correct'': agreement
with the reference crossing-form index of Section~\ref{sec:bench}, cross-checked by doubled sampling, homotopies
and the Radau recount. All errors of the sign-change formula are $-2$}\label{tab:rho}
\begin{tabular}{@{}lrccc@{}}
\toprule
Method & $N$ & correct & median [s] & max [s]\\
\midrule
$\rho$-winding & 500 & 53/55 & 0.11 & 0.30\\
 & 2000 & 55/55 & 0.26 & 0.39\\
 & 10000 & 55/55 & 1.11 & 1.98\\
 & 25000 & 55/55 & 2.68 & 3.23\\
\midrule
sign change & 100 & 48/55 & 0.04 & 0.35\\
 & 400 & 51/55 & 0.12 & 1.39\\
 & 1600 & 55/55 & 0.46 & 6.04\\
\bottomrule
\end{tabular}
\end{table}

Table~\ref{tab:rho} shows that both methods agree at adequate sampling. The $\rho$-winding method is
more robust at sparse sampling and has a smaller maximum time; the sign-change formula is faster at its
coarsest setting but then misses equal-sign pairs inside subintervals. Every error observed in
Table~\ref{tab:rho} is $-2$, consistent with one undetected pair per orbit (Corollary~\ref{cor:pair}). We therefore do not claim a computational
advantage for the plain index computation. The advantages of the crossing-form approach lie
elsewhere: every contribution is attached to a time interval and a sign (Fig.~\ref{fig:crossings}),
which is what connects the index to the intra-period eigenvalue motion of Section~\ref{sec:frame}; its
checks have a certified counterpart; and the same scalar $h_y$ applies unchanged to the end-point path
of a family (Theorem~\ref{thm:jump}).

\subsection{Orbits near degenerate members}\label{sec:near}
For the benchmark orbits that are near-degenerate or did not match, the family was followed by
pseudo-arclength continuation in the initial data (energy free), the zero of $\det(F-I)$ was located,
(H1) and (H2) were checked on the end-point path with $y$ the kernel vector at the zero, and the
indices on both sides were counted directly. Table~\ref{tab:near} lists the results.

\begin{table*}[t]\centering\footnotesize\setlength{\tabcolsep}{3.5pt}
\caption{Benchmark orbits near a degenerate member $s_\ast$. $\Gamma^\ast-\Gamma_{\rm pub}$: Jacobi
constant at $s_\ast$; ``turn'': $\Gamma$ has a turning point at $s_\ast$; $\mu$ (pub.\ side) is
counted on the side of $s_\ast$ where the published initial condition lies, $\mu$ (other side) on the
opposite side; $\muRS(s_\ast)$ from Theorem~\ref{thm:jump}}\label{tab:near}
\begin{tabular}{@{}rlllcccccc@{}}
\toprule
row & sys & family & $\Gamma^\ast-\Gamma_{\rm pub}$ & turn & $\kappa$ & $\mu$ pub.\ side & $\mu$ other & $\muRS(s_\ast)$ & publ.\\
\midrule
18 & JE & DPO (planar) & $-1.90\times10^{-6}$ & no & $+1$ & 5 & 6 & 5.5 & 6\\
86 & JE & $g$-LPO1$^3$ ($xz$) & $-5.62\times10^{-6}$ & yes & $+1$ & 13 & 14 & 13.5 & 14\\
162 & SE & Green 14/13 ($xz$) & $-5.4\times10^{-10}$ & yes & $+1$ & 13 & 14 & 13.5 & 14\\
169 & SE & halo--polar ($xz$) & $-6.3\times10^{-11}$ & yes & $+1$ & 3 & 4 & 3.5 & 3\\
\midrule
65, \phantom{1}76 & JE & $g$-LPO1$^3$ ($x$-axis) & \multicolumn{7}{l}{(H2) fails: a second pair near $1$,
$\sigma_{2n-1}(F-I)\approx5$--$7\times10^{-5}$}\\
64, 142 & & & \multicolumn{7}{l}{unresolved: several sign changes of $\det(F-I)$ at the resolution limit}\\
166 & SE & Green 14/13 ($xz$) & \multicolumn{7}{l}{unresolved: continuation at fixed $x_0$ left the family}\\
\bottomrule
\end{tabular}
\end{table*}

In the four cases where the hypotheses hold, the counted jump equals the predicted one and the parity
rule holds on both sides. Rows 18, 86 and 162 are exactly the three orbits of Table~\ref{tab:bench}
that lie near a degenerate member, and in each the published index is our index on the other side of
$s_\ast$. The side on which our refined representatives lie is not a numerical
artefact. For rows 18, 86 and 162 the stability index $\nu=(\lambda+\lambda^{-1})/2$ of the multiplier
pair closest to $1$ is $1-8.1\times10^{-3}$, $1-1.03\times10^{-2}$ and $1-2.0\times10^{-3}$,
respectively, and changes by less than $10^{-8}$ when the integration tolerance is varied from
$10^{-10}$ to $10^{-13}$; the $\rho$-winding implementation \citep{vanKoertCZcode} applied to the same
paths returns $5$, $13$ and $13$. For row 86 the small value of $\Gamma^\ast-\Gamma_{\rm pub}$ reflects the
quadratic dependence of $\Gamma$ on the family parameter near a turning point rather than proximity in
phase space. For row 162 the distance $5.4\times10^{-10}$ is below the rounding of the tabulated $\Gamma$
($5\times10^{-9}$): the tabulated $\Gamma$ alone cannot distinguish the orbit from the
degenerate one, whose
Robbin--Salamon index is $13.5$, and both $13$ and $14$ are legitimate for orbits in any neighbourhood of
it. For rows 18 and 86 the published initial condition lies on our side by much more than the
rounding. For row 86 the degenerate member is a turning point of $\Gamma$ (Fig.~\ref{fig:family}), and
the orbit of the same family with the published $\Gamma$ on the far side of the turning point has the
published index $14$; for row 18, $\Gamma$ is monotone and the degeneracy is a branch point. The tables
alone do not tell whether the published value was computed at a member on the other side or assigned
from the family. Row 169, whose $\Gamma$ is tabulated to 15 digits, lies $6\times10^{-11}$ from a
turning point, on the side whose index is the published one; our index agrees with the published value,
and this row is not among the disagreements.

\section{Discussion}\label{sec:discussion}

\subsection{What the 2006 indicator measures}\label{sec:disc2006}
\citet{HsiaoScheeres2006} identified the departure of
STM eigenvalues from the unit circle during a period as transient instability and derived conditions
for it in terms of Krein-type collisions in time. Proposition~\ref{prop:growth} confirms that, in orthogonal or
symplectic frames, every such departure implies error amplification in the frame in which it is
observed, so that conclusion of the 2006 paper stands; what changes is its interpretation. The departures
themselves depend on the frame (Proposition~\ref{prop:frame}, Fig.~\ref{fig:dro}), and when the
transverse monodromy is semisimple and elliptic every one of them can be removed by a contractible
periodic symplectic frame (Theorem~\ref{thm:remove}). This removal is a statement about invariance
rather than a practical recipe: the removing frame is in general neither orthogonal nor realizable by
rotating physical axes (Remark~\ref{rem:2006}), and when the monodromy has eigenvalues off the unit
circle the excursions at $t=T$ cannot be removed, because the end-point spectrum is frame invariant. What
no such frame changes is the signed number of
passages through the eigenvalue $1$, the CZ index. Interior collisions at $-1$ and excursions into
quadruples do not enter this count, although an end-point multiplier $-1$ is itself frame invariant.

\subsection{Monitoring error growth}\label{sec:discerr}
For navigation and station keeping the relevant quantity is the
amplification of errors, which is measured by the singular values of the STM (equivalently by
finite-time Lyapunov exponents), not by its eigenvalues. Singular values are the same in all orthogonal
frames, so the worst-case Euclidean amplification factors in synodic and RIC axes agree, and they detect amplification that eigenvalues miss,
such as along-track drift on a spectrally stable orbit ($\|M\|_2=45$ in Fig.~\ref{fig:dro}). We
therefore recommend singular values, not intra-period eigenvalues, as the indicator of transient error
growth.

\subsection{The index as a family label}\label{sec:disclabel}
The index is constant along a family between degenerate
members and changes by $\pm1$ at corank-one passages, with a sign given by one scalar on the end-point
path (Theorem~\ref{thm:jump}). This makes it a robust label for continuation software and for
catalogues of periodic orbits, provided the orbit is specified by its initial condition and not only by
its energy: near a turning point of $\Gamma$ two orbits of the same family with the same $\Gamma$ have
different indices (Remark~\ref{rem:fold}).

\subsection{Limitations}\label{sec:disclim}
(i) The sign-change formula is not faster or more robust than $\rho$-winding for
the plain index computation (Table~\ref{tab:rho}). (ii) The checks are floating-point checks at grid
nodes, not a computer-assisted proof; a version with validated integration and interval bounds on
$\sigma_{2n-1}$ and on the adjugate is in preparation. (iii) Degeneracies of corank two, such as two
pairs reaching $1$ together, are outside (H1) and need the multi-dimensional crossing form; three
benchmark rows remain unresolved for this reason or because of the resolution limit. (iv) Orbits that
pass close to a primary require regularization and a transverse frame that extends across collision.

\section{Conclusions}\label{sec:conclusions}

The eigenvalues of the STM of a periodic orbit during a period depend on the frame in which the errors
are expressed, including physically realizable orthogonal frames, whereas the singular values are
unchanged by orthogonal frames for a fixed choice of error coordinates. In orthogonal or symplectic
frames, eigenvalue excursions off the unit circle imply error amplification but are not necessary for it,
and
when the transverse monodromy is semisimple and elliptic they can be removed by a contractible
symplectic change of frame. The part of the intra-period eigenvalue motion that survives every
contractible symplectic change of frame, for fixed end points, is the Conley--Zehnder index, the signed
count of passages through $1$. We gave an interval formula for this
count that needs no location of crossings, an adjugate-based condition that rules out missed
equal-sign crossing pairs when verified throughout an interval, and an extension to orbits arbitrarily close to degenerate ones by transfer along the
family. On 175 published benchmark orbits of the CR3BP, the method reproduces 180 of 184 published
indices on identified orbits; of the other four, three disagree with ours and one is undecided. For the
refined representatives used here, two discrepancies occur near
degenerate members, where the published values coincide with the indices obtained on the opposite side;
one further orbit cannot be distinguished from a degenerate one at the precision of the table; for the
remaining case, our value is the one given by the iteration formula.

\begin{appendices}
\section{Proofs}\label{app:proofs}

We use the following properties of the Robbin--Salamon index $\muRS$, defined on continuous paths
$\Psi:[a,b]\to\Sp(2n)$ with values in $\tfrac12\mathbb Z$ \citep{RobbinSalamon1993}:
(R1) invariance under homotopies with fixed end points; (R2) additivity under catenation, $\muRS(\Psi_1\#\Psi_2)=\muRS(\Psi_1)+\muRS(\Psi_2)$, where
$\Psi_1\#\Psi_2$ is the path $\Psi_1$ followed by $\Psi_2$ (the end point of $\Psi_1$ being the start
point of $\Psi_2$);
(R3) the crossing formula for $C^1$ paths with regular crossings, with half weights at the end points,
which reduces to~\eqref{eq:rs} for $\Psi(0)=I$; (R4) $\muRS(G\Psi)=\muRS(\Psi)+2\mu(G)$ for a loop $G$
at $I$; (R5) every $C^1$ path is homotopic with fixed end points to one with only regular crossings; (R6) a constant path has index $0$. From (R1), (R2), (R6) follows
(R7) $\muRS(\bar\Psi)=-\muRS(\Psi)$ for the reversed path $\bar\Psi(t)=\Psi(a+b-t)$. For a non-degenerate
path from $I$, $\muCZ=\muRS$.

\begin{lemma}[Square]\label{lem:square}
Let $H:[0,1]^2\to\Sp(2n)$ be continuous with edges $\beta(t)=H(0,t)$, $\tau(t)=H(1,t)$,
$\lambda(r)=H(r,0)$, $\rho(r)=H(r,1)$. Then $\muRS(\tau)=\muRS(\beta)+\muRS(\rho)-\muRS(\lambda)$.
\end{lemma}
\begin{proof}
$\bar\lambda\#\beta\#\rho$ and $\tau$ have the same end points and are homotopic with fixed end points
through the square. Apply (R1), (R2), (R7).
\end{proof}

\subsection{Proof of Theorem~\ref{thm:remove}}

\begin{lemma}[Normal form of a semisimple elliptic matrix]\label{lem:normal}
Let $M\in\Sp(2n)$ be diagonalizable over $\mathbb C$ with $\sigma(M)\subset S^1$. Then there are
$P\in\Sp(2n)$ and $\varphi_1,\dots,\varphi_n\in(-\pi,\pi]$ with
$P^{-1}MP=R(\varphi_1)\diamond\cdots\diamond R(\varphi_n)$, where
$R(\varphi)=\begin{pmatrix}\cos\varphi&\sin\varphi\\-\sin\varphi&\cos\varphi\end{pmatrix}=e^{\varphi J}$
and $\diamond$ is the symplectic direct sum. For $\lambda=e^{i\theta}$, $\theta\in(0,\pi)$, the number of
$\varphi_j=\theta$ (resp.\ $-\theta$) is the number of positive (resp.\ negative) eigenvalues of the
Krein form $h_\lambda(v,w)=-i\,\bar v^\top Jw$ on the eigenspace $E_\lambda$.
\end{lemma}
\begin{proof}
Extend $\omega(x,y)=x^\top Jy$ bilinearly to $\mathbb C^{2n}$. If $Mv=\lambda v$ and $Mw=\nu w$, then
$\omega(v,w)=\lambda\nu\,\omega(v,w)$, so eigenspaces are $\omega$-orthogonal unless $\lambda\nu=1$, i.e.\ $\nu=\lambda^{-1}=\bar\lambda$ on the
unit circle.
The real subspaces $V_0$, $V_\pi$ and $V_\theta=(E_{e^{i\theta}}\oplus E_{e^{-i\theta}})\cap\mathbb R^{2n}$
are therefore $M$-invariant, pairwise $\omega$-orthogonal and symplectic. On $V_0$, $V_\pi$, $M=\pm I$ and
any symplectic basis works. For $\theta\in(0,\pi)$, $h_\lambda$ is Hermitian and non-degenerate on
$E_\lambda$; choose a basis $v_k=x_k+iy_k$ with $h_\lambda(v_k,v_l)=2\sigma_k\delta_{kl}$,
$\sigma_k=\pm1$. Then $\omega(x_k,x_l)=\omega(y_k,y_l)=0$, $\omega(x_k,y_l)=\sigma_k\delta_{kl}$, and
$Mx_k=\cos\theta\,x_k-\sin\theta\,y_k$, $My_k=\sin\theta\,x_k+\cos\theta\,y_k$. With
$(q_k,p_k)=(x_k,y_k)$ if $\sigma_k=1$ and $(y_k,x_k)$ if $\sigma_k=-1$, the matrix of $M$ on
$\mathrm{span}(q_k,p_k)$ is $R(\sigma_k\theta)$. Collecting the pairs gives $P$ with $P^\top JP=J$.
\end{proof}

\begin{lemma}[Homotopy classes]\label{lem:classes}
Paths $\Psi_1,\Psi_2$ from $I$ to the same $M$ are homotopic with fixed end points if and only if
the loop $\Psi_2\Psi_1^{-1}$ has Maslov index $0$; every $k\in\mathbb Z$ is attained by some $\Psi_2$.
\end{lemma}
\begin{proof}
A homotopy $H_r$ with fixed end points gives the homotopy of loops $H_r\Psi_1^{-1}$ from the constant
loop; conversely, a null-homotopy $G_r$ of $G=\Psi_2\Psi_1^{-1}$ gives $G_r\Psi_1$. The Maslov index is
an isomorphism $\pi_1(\Sp(2n))\to\mathbb Z$ \citep{SalamonZehnder1992,Long2002}, and
$\Psi_2=L\Psi_1$ with $L(t)=R(2\pi kt/T)\diamond I$ attains $k$.
\end{proof}

\begin{proof}[Proof of Theorem~\ref{thm:remove}]
With $P,\varphi_j$ from Lemma~\ref{lem:normal} and $w\in\mathbb Z$, put
$\Psi_w(t)=P\big(R(\tfrac tT(\varphi_1+2\pi w))\diamond R(\tfrac tT\varphi_2)\diamond\cdots\diamond
R(\tfrac tT\varphi_n)\big)P^{-1}$. Each $\Psi_w(t)$ is conjugate to a direct sum of rotations, so its
spectrum lies on $S^1$; $\Psi_w(0)=I$, $\Psi_w(T)=M$, and $\Psi_w\Psi_0^{-1}=PL_wP^{-1}$ with
$L_w(t)=R(2\pi wt/T)\diamond I$. Since $\Sp(2n)$ is connected, $PL_wP^{-1}$ is homotopic as a loop to
$L_w$, whose Maslov index is $w$. By Lemma~\ref{lem:classes} the $\Psi_w$ meet every homotopy class.
The second statement was proved in the main text.
\end{proof}

\subsection{Proof of Theorem~\ref{thm:interval}, general case}

\emph{Irregular crossings.} Assume $d(a)d(b)\neq0$. Let $\mathcal U$ be the set of $C^1$ paths with the
end points of $\Psi$ that satisfy (H1) and (H2) with the same $y$; it is open in the $C^0$ topology,
because $\sigma_{2n-1}(\Psi(t)-I)$ and $h_y(t)$ are continuous on the compact interval. Paths in
$\mathcal U$ meet $\Sigma$ only in $\Sigma_1$, which near each of its points is a smooth hypersurface:
the derivative of $\det(\cdot-I)$ at $W\in\Sigma_1$ in the direction $W\mapsto W\exp(rJvv^\top)$ equals
$\tr(\operatorname{adj}(W-I)WJvv^\top)=c\,|v|^4\neq0$ by Lemma~\ref{lem:adj}. A crossing of a path in
$\mathcal U$ is regular if and only if $d'\neq0$ there, i.e.\ the path is transverse to $\Sigma_1$. By
the parametric transversality theorem applied to $\Psi\exp\big(J\sum_k\varepsilon_k\beta(t)E_k\big)$, with
$\{E_k\}$ a basis of the symmetric matrices and $\beta$ a cut-off equal to $1$ near the zeros of $d$ and
vanishing near $a,b$, almost every small $\varepsilon$ gives a path in $\mathcal U$ with only regular
crossings, homotopic to $\Psi$ with fixed end points inside $\mathcal U$. (R1) and the regular case give
the claim.

\emph{End points on $\Sigma_1$.} Suppose $d(b)=0$ with kernel $\mathbb Rv$, and let
$E(r)=\Psi(b)\exp(rJvv^\top)$, $r\in[0,r_1]$. For small $r_1$, $E$ satisfies (H1), (H2) with the same $y$,
$E(r)\notin\Sigma$ for $r>0$, and $\sgn d(E(r_1))=\sgn c=\kappa$. The generator of $E$ at $r=0$ is
$S_E=-J\Psi(b)Jvv^\top\Psi(b)^{-1}$. Since $\Psi(b)\in\Sp(2n)$ implies $\Psi(b)J=J\Psi(b)^{-\top}$ and $J^2=-I$,
\[
S_E=\Psi(b)^{-\top}vv^\top\Psi(b)^{-1}=ww^\top,
\]
with $w=\Psi(b)^{-\top}v$, which is symmetric and positive semidefinite, and, because $\Psi(b)v=v$,
$v^\top S_Ev=\big((\Psi(b)^{-1}v)^\top v\big)^2=|v|^4>0$; so $r=0$ is a
regular end-point crossing and $\muRS(E)=\tfrac12$ by (R3). After reparametrizing so that the
catenation $\Psi\#E$ is $C^1$, it satisfies (H1), (H2) with non-degenerate end points, and by the case
already proved and (R2),
$\muRS(\Psi)+\tfrac12=\kappa(\kappa-\sgn d(a))/2$, which is the claim with $\sgn d(b)=0$. The case
$d(a)=0$ is symmetric, using (R7). If $d(a)=d(b)=0$, the construction is applied at both ends and the
two half contributions are combined by catenation.\hfill$\square$

\subsection{Proof of Theorem~\ref{thm:degen}}

Let $W_0=\Psi(T)$. By Lemma~\ref{lem:adj} and continuity, there is a neighbourhood $B$ of $W_0$ on which
$\dim\ker(W-I)\le1$ and $h_v(W)\neq0$. Choose $\delta$ so small that $G(t)=\Psi(t)^{-1}\tilde\Psi(t)$ lies
in a neighbourhood of $I$ on which the principal logarithm is a diffeomorphism onto a neighbourhood of
$0$ in $\mathfrak{sp}(2n)$, and so that $\rho(r)=W_0\exp(rX(T))\in B$ for $r\in[0,1]$, where
$X=\log G$. Then $H(r,t)=\Psi(t)\exp(rX(t))$ is a square from $\Psi$ $(r=0)$ to $\tilde\Psi$ $(r=1)$.
Its edge at $t=0$ is constant (index $0$ by (R6)); its edge at $t=T$ is $\rho$, which lies in $B$, so
since $\rho$ is smooth, Theorem~\ref{thm:interval} gives
$\muRS(\rho)=\varepsilon\,\sgn\det(\tilde\Psi(T)-I)/2$. Lemma~\ref{lem:square} yields (b). Both signs of
$\det(\tilde\Psi(T)-I)$ occur, e.g.\ for $\tilde\Psi(t)=\Psi(t)\exp(\pm\eta\phi(t)Jvv^\top)$ with
$\phi(0)=0$, $\phi(T)=1$ and small $\eta>0$. Since $\muCZ(\tilde\Psi)\in\mathbb Z$, this gives (a) and
(c).\hfill$\square$

\section{Conventions}\label{app:conv}

\citet{Moreno2024} and \citet{Aydin2023arXiv} write the symplectic form with $\Omega=-J$. The crossing
formula, Lemma~\ref{lem:adj}, Theorems~\ref{thm:interval}, \ref{thm:degen}, \ref{thm:jump} and their
proofs use only $J^\top=-J$, $J^2=-I$ and $W^\top JW=J$, so they hold verbatim with $\Omega$ in place of
$J$, provided the generator $S$ is defined by $\dot\Psi=\Omega S\Psi$ with the same matrix. Two statements
depend on the choice and are formulated for $J$: the parabolic sign $s$ in Eq.~\eqref{eq:csign} and
Corollary~\ref{cor:bif}, and the map $\rho$ below. For $W=\begin{pmatrix}1&s\\0&1\end{pmatrix}$ one has
$\operatorname{adj}(W-I)=s\,v(Jv)^\top=-s\,v(\Omega v)^\top$ with $v=e_1$, so in the $\Omega$ convention the
same matrix has constant $c=-s$; Eq.~\eqref{eq:csign} and Corollary~\ref{cor:bif} then hold with
$-s$ in place of $s$. With
$\dot\Psi=\Omega S\Psi$, a positive definite quadratic Hamiltonian has positive index, the normalization of
\citet{ConleyZehnder1984}, \citet{SalamonZehnder1992} and \citet{Moreno2024}, provided Hamilton's equations
take the form $\dot z=\Omega\nabla H$, as the standard equations do when the state is ordered as $(p,q)$;
then $S=\nabla^2H$. If instead the flow $\dot z=J\nabla H$ of Section~\ref{sec:background}, with the state
ordered as $(q,p)$, is written as $\dot\Psi=\Omega S_\Omega\Psi$, then $S_\Omega=-\nabla^2H$, every crossing
form changes sign, and the index computed with $\Omega$ is the negative of the index computed with $J$. In
the $J$ convention of Section~\ref{sec:background}, $S=\nabla^2H$, and a positive definite quadratic
Hamiltonian again has positive index.

Two maps $\Sp(2n)\to S^1$ appear in the literature and should not be confused. The rotation function
$\rho$ of \citet{SalamonZehnder1992} is defined from the eigenvalues and their Krein signatures. The
polar map is $\rho_{\rm pol}(W)=\det_{\mathbb C}(X+iY)$, where $\begin{pmatrix}X&Y\\-Y&X\end{pmatrix}$ is the
orthogonal factor in the polar decomposition of $W$. Both restrict to $\det_{\mathbb C}$ on
$\Sp(2n)\cap O(2n)\cong U(n)$, onto which $\Sp(2n)$ deformation retracts, so they have the same degree
along every loop; this degree is the Maslov index $\mu(G)$ used in Theorem~\ref{thm:loop} and
Lemma~\ref{lem:classes}. For $R(\varphi)=e^{\varphi J}$ in $\Sp(2)$, $\rho_{\rm pol}(R(\varphi))=e^{i\varphi}$.
With $\Omega$, the orthogonal factor of $e^{\varphi\Omega}$ has $Y=-\sin\varphi$, so the map must be taken as
$\det_{\mathbb C}(X-iY)$ for rotations generated by $\Omega$ to have positive degree; the implementation
\citep{vanKoertCZcode} does this by reading the lower-left block of the orthogonal factor. For paths
that are not loops the two maps differ. For a non-degenerate path, an admissible extension whose added
segment stays in $\Sp^\ast(2n)$ and ends at $W^{+}$ or $W^{-}$ makes $\rho_{\rm pol}^2$ a loop in $S^1$, and its
degree equals $\muCZ$ \citep[Proposition~10 and Corollary~11 of the arXiv version]{Gutt2014GCZ}; this is
the formula used by $\rho$-winding in Section~\ref{sec:rho}.

For the eigenvalue $1$ with a single Jordan block of size two, the parabolic sign $s$ is the sign in
the normal form $\begin{pmatrix}1&s\\0&1\end{pmatrix}$ of \citet{Gutt2014NF}, which uses the same $J$.
Equivalently, on the generalized eigenspace $E$ of $1$, $(W-I)|_E=s\,vv^\top J|_E$, and the quadratic
form $x\mapsto\omega(x,(W-I)x)$ on $E$ is semidefinite with sign $-\sgn s$. In the convention of
\citet{Long2002}, which uses $-J$, the block $N_1(1,b)$ has $s=-b$ after the coordinate swap
$(q,p)\mapsto(p,q)$. Equation~\eqref{eq:csign} follows from
$\operatorname{adj}(W-I)=c\,v(Jv)^\top$ with $c=s\det\big((W-I)|_F\big)$, $F$ the sum of the other
generalized eigenspaces, and the sign of $\det((W-I)|_F)$ is $(-1)^{h_+}$ (each positive hyperbolic
pair contributes a negative factor, all other eigenvalues positive factors).

\section{Reproducibility}\label{app:repro}

All computations were done in Python 3 with NumPy, SciPy and SymPy. The code consists of: the CR3BP
equations, symmetric differential correction and transverse frame; the crossing-form index with its
checks; the sign-change formula; the family continuation and degenerate-member analysis; the
comparison with \citet{vanKoertCZcode}; and the scripts that generate Figs.~\ref{fig:sp2}--\ref{fig:family}
and Tables~\ref{tab:bench}--\ref{tab:near}. Physical parameters are those of \citet{Moreno2024} for JE
and SE and $\mu=0.012150586$ for the Earth--Moon example. A MATLAB version of the
scripts for Figs.~\ref{fig:sp2}--\ref{fig:family} is provided as well; run in GNU Octave~8.4 it
reproduces the numbers quoted in the text and captions, with a different integrator. The supplementary
file \texttt{benchmark\_orbits.csv} lists, for every benchmark row, the mass parameter, the tabulated
and the starting $x_0$ (they differ only for the emended row, which is annotated), the refined initial
condition (position and synodic velocity), the period, the closure error, the correction method, and the
published and computed indices, and the sign-change diagnostics (index, mode, number and total length
of flagged intervals, start check). The supplementary file \texttt{independent\_radau\_recount.csv} lists,
for every benchmark row and cover, the published index, the index counted with DOP853 and the index
recounted with the Radau integrator (Section~\ref{sec:bench}). Both files are provided with the
manuscript. The code is available from the author on request during review and will be deposited in a
public repository with a DOI upon acceptance.

\end{appendices}

\bibliography{refs}

\section*{Statements and Declarations}

\bmhead{Funding} This work was supported by the National Science and Technology Council (NSTC), Taiwan,
under grant NSTC 115-2221-E-032-020.

\bmhead{Competing interests} The author has no relevant financial or non-financial interests to disclose.

\bmhead{Author contributions} F.-Y.~Hsiao is the sole author and carried out the conceptualization,
analysis, computations and writing.

\bmhead{Data availability} The benchmark initial conditions and published indices are taken from the
supplementary tables of \citet{Moreno2024}. The files \texttt{benchmark\_orbits.csv} and
\texttt{independent\_radau\_recount.csv} are provided with this manuscript as supplementary material. All
other data are generated by the code described in Appendix~\ref{app:repro} and are available from the
author on request.

\bmhead{Code availability} The Python code used for all computations, and a MATLAB version of the
figure scripts, are available from the author on request and will be deposited in a public repository
upon acceptance.

\bmhead{Ethics approval} Not applicable.

\bmhead{Acknowledgements} The author thanks the authors of \citet{Moreno2024} and \citet{vanKoertCZcode}
for making their tables and code publicly available.

\end{document}